\documentclass[
reprint,
amsmath,amssymb,
aps,
prb,
superscriptaddress,
nobalancelastpage,
nobibnotes
]{revtex4-2}

\usepackage{graphicx}
\usepackage{xcolor}

\usepackage{amsmath}
\usepackage{mathtools}
\usepackage{dcolumn}
\usepackage{bm}
\usepackage{float}
\usepackage{physics}
\usepackage[colorlinks=true,citecolor=blue,linkcolor=red,urlcolor=blue]{hyperref}
\begin{document}

\title{{\color{black}Disorder-enhanced localization lengths in non-Hermitian random lattices}}

\author{E. T. Kokkinakis}
\affiliation{ITCP, Department of Physics, University of Crete, 70013 Heraklion, Greece}
\affiliation{Institute of Electronic Structure and Laser, Foundation for Research and Technology-Hellas (FORTH), 71110 Heraklion, Greece}

\author{K. G. Makris}
\affiliation{ITCP, Department of Physics, University of Crete, 70013 Heraklion, Greece}
\affiliation{Institute of Electronic Structure and Laser, Foundation for Research and Technology-Hellas (FORTH), 71110 Heraklion, Greece}

\author{E. N. Economou}
\affiliation{ITCP, Department of Physics, University of Crete, 70013 Heraklion, Greece}
\affiliation{Institute of Electronic Structure and Laser, Foundation for Research and Technology-Hellas (FORTH), 71110 Heraklion, Greece}
\date{\today}

\begin{abstract}
Increasing the disorder strength in random lattices is conventionally expected to reinforce Anderson localization by reducing the localization lengths of the associated eigenstates. Here, focusing on one-dimensional systems, we show that this intuition can fail: localization lengths associated with eigenenergies outside the unperturbed band may anomalously increase at weak disorder, even in conventional Hermitian settings, before eventually decreasing. {\color{black}In non-Hermitian lattices with predominantly imaginary onsite disorder, the enhancement can occur over a region of the complex-energy plane containing a substantial fraction of the spectrum. By expanding the Lyapunov exponent to second order in the disorder strength at fixed energy, we derive a criterion for whether the localization length initially increases or decreases. When the quadratic term vanishes, higher onsite moments can produce opposite responses for different balanced disorder distributions.} We further show that the enhancement persists up to an energy-dependent finite disorder strength and that spatial correlations can {\color{black}reverse the initial response while preserving the local disorder distribution}. These results establish onsite statistics and spatial correlations as independent tools for engineering not only the degree of localization, but also its response to increasing disorder.
\end{abstract}
\maketitle
\section{Introduction}

Anderson localization~\cite{Anderson1958,LeeRamakrishnan1985} has attracted sustained attention in condensed-matter physics for decades as the paradigmatic mechanism by which disorder suppresses transport through destructive interference and localizes otherwise extended waves. Nowadays, it is established that three-dimensional (3D) systems can host mobility edges separating extended from localized states~\cite{Mott1967,Thouless1974,Anderson1980,MacKinnonKramer1981,KramerMacKinnon1993}; as disorder increases, these mobility edges eventually disappear at a critical disorder strength, beyond which the entire spectrum becomes localized~\cite{Abrahams1979,LeeRamakrishnan1985}. In one and two dimensions (1D and 2D), in contrast, infinitesimal random on-site disorder is sufficient to localize all modes in the thermodynamic lattice-size limit~\cite{MottTwose1961,Thouless1972,Abrahams1979}.

In recent years, research on Anderson localization has been actively extended to non-Hermitian systems, driven by the broader development of non-Hermitian physics and its experimental accessibility in the optical domain~\cite{Guo2009,Ruter2010,Regensburger2012,ElGanainy2018}. In photonic platforms, gain and loss provide a direct route for realizing non-Hermitian disorder through random complex potentials~\cite{Tzortzakakis2020,Weidemann2021}. This has revealed wave phenomena with no direct Hermitian analogue, including constant-intensity waves~\cite{Makris2017,Makris2020, Rivet2018,Steinfurth2022}, abrupt wave packet jumps between distant lattice sites~\cite{Tzortzakakis2021,Weidemann2021,Leventis2022,Longhi2023,Kokkinakis2024,Kokkinakis2025,Kokkinakis2025OffDiagonal,Komis2025,Beck2026}, and scale-free localization~\cite{Li2021,Liu2021,Guo2023,Molignini2023,Li2023ScaleFree,Yilmaz2024,Wang2025Circuit}. As a result, non-Hermitian disorder has emerged as a distinct setting in which the conventional principles of Anderson localization must be revisited~\cite{Tzortzakakis2020,HuangShklovskii2020,Luo2021,Kawabata2021,LuoTransfer2021,Luo2022,Samanta2025,Kokkinakis2026Impurity,Mattiello2026}.

Traditionally, Anderson-localization studies have focused on how disorder affects the extended Bloch states of the unperturbed band, especially near the band center~\cite{Thouless1972,Anderson1980,PichardSarma1981,MacKinnonKramer1981,Zdetsis1985,KramerMacKinnon1993,deMoura1998,Izrailev1999,Titov2005,Izrailev2012,Vanoni2026}. This perspective has shaped the common expectation that localization strength increases monotonically with disorder. Although disorder broadens the spectrum beyond the unperturbed band edges, out-of-unperturbed-band states~\cite{EconomouCohen1972,Zdetsis1985,SoukoulisZdetsisEconomou1986} do not originate from extended Bloch waves, but are typically viewed as strongly localized spectral-tail states that, at weak disorder, account for only a small fraction of the density of states~\cite{Lifshitz1964,HalperinLax1966,Frohlich1985,Karcher2024}.

The seemingly secondary role of out-of-unperturbed-band states, however, changes fundamentally in the presence of non-Hermitian disorder~\cite{Tzortzakakis2020,HuangShklovskii2020,Luo2021,LuoTransfer2021,Luo2022}. Since the unperturbed tight-binding spectrum lies on the real axis, even weak complex disorder generally drives eigenvalues away from its 1D spectral support and into the complex-energy plane~\cite{Tzortzakakis2020,Tzortzakakis2021,Kokkinakis2025OffDiagonal}. Consequently, out-of-unperturbed-band states are no longer associated only with band-edge fluctuations, but constitute the \textit{typical} spectrum of a disordered non-Hermitian lattice~\cite{Tzortzakakis2020,Tzortzakakis2021,Leventis2022,Kokkinakis2025OffDiagonal}, elevating their localization properties to a central question. Previous works in non-Hermitian disorder have primarily focused on Anderson transitions~\cite{HuangShklovskii2020,Luo2021,Kawabata2021,LuoTransfer2021,Luo2022,Sun2024Hybrid,Wang2025Complex,Wang2026SkinAnderson}, finite-size spectral metrics and propagation dynamics ~\cite{Longhi2015Robust,Longhi2017,Tzortzakakis2020,Tzortzakakis2021,Weidemann2021,Leventis2022,Longhi2023,Kokkinakis2024,Kokkinakis2025,Kokkinakis2026DefectDriven,Kokkinakis2025OffDiagonal}, leaving the disorder dependence of localization lengths across this complex spectrum largely unexplored.

Here we show that, contrary to common intuition, increasing disorder can initially weaken localization rather than strengthen it. Specifically, at fixed energies outside the unperturbed band, the localization length may increase at weak disorder before eventually decreasing as the disorder strength is further augmented. {\color{black}In Hermitian lattices, this nonmonotonic response is associated with spectral-tail states, whereas in non-Hermitian systems with predominantly imaginary disorder, it can involve a substantial fraction of the complex spectrum.} To uncover the underlying mechanism, we derive the weak-disorder sign criterion governing the initial response of localization length to increasing disorder and show that the enhancement develops into finite-disorder maxima whose positions vary systematically with energy. 
{\color{black}We further demonstrate that the initial localization-length response can be engineered through the statistical properties of the random potential. In the particular case of balanced complex disorder, higher-order moments of the onsite potential determine whether localization is initially strengthened or weakened. Beyond this special case, spatial correlations provide an additional means of controlling and even reversing the initial response without altering the local disorder distribution.}

Our paper is organized as follows. In Sec.~II, we introduce the model and derive the weak-disorder criterion governing the initial localization-length response to disorder. In Sec.~III, we examine the spectral weight associated with disorder-enhanced localization lengths and characterize the corresponding finite-disorder maxima. Section~IV investigates the role of higher-order onsite moments, while Sec.~V demonstrates how spatial correlations can control and reverse the response. Finally, in Sec.~VI, we discuss the broader implications of our findings and summarize our conclusions.

\section{Model and weak-disorder localization response}
\label{sec:weak_response}

\begin{figure}
    \centering
    \includegraphics[width=1\columnwidth]{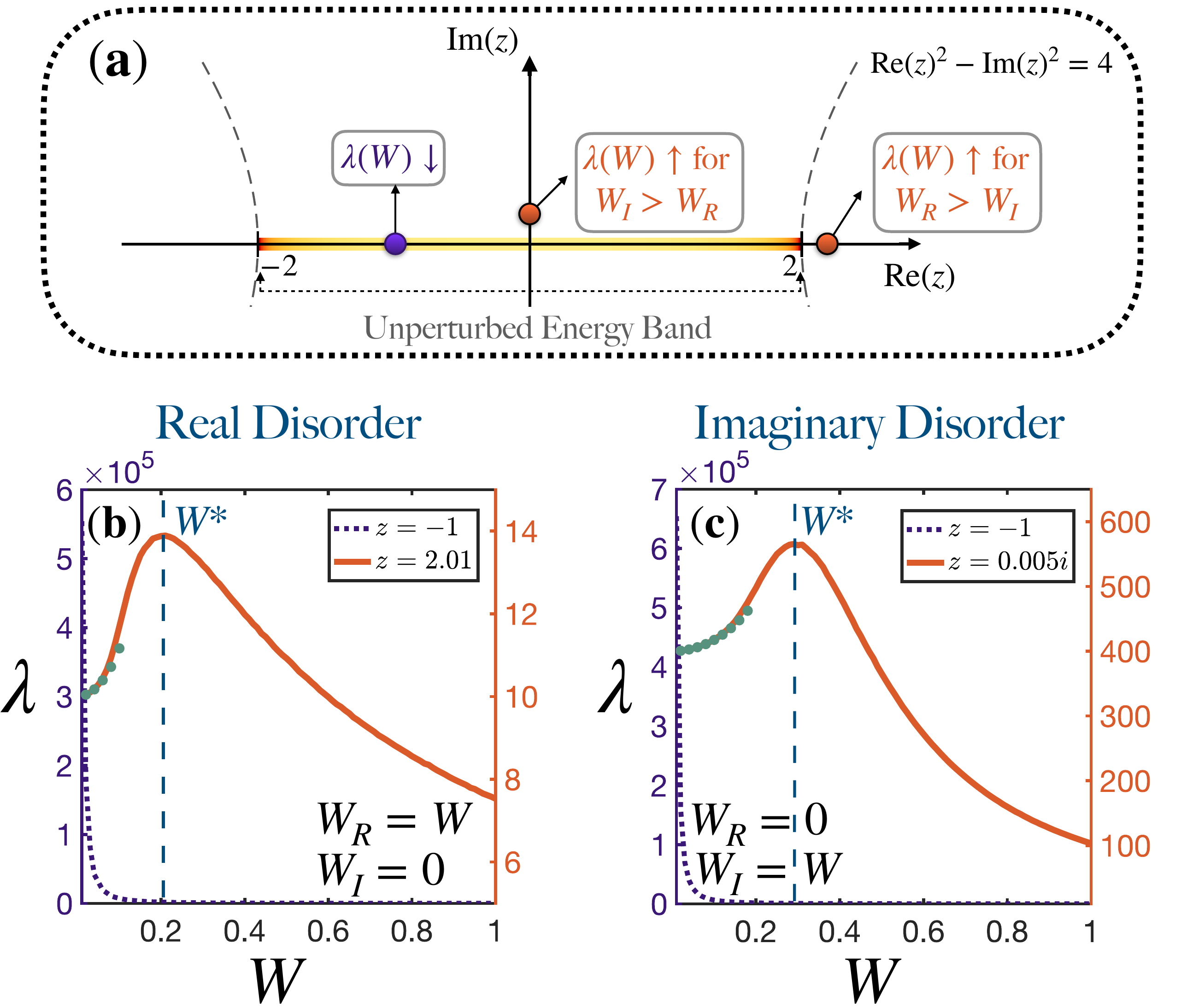}
\caption{\textbf{Weak-disorder response of localization lengths}.
(a) Schematic of the weak-disorder response in the complex-energy plane. The unperturbed band is \(z=E\in[-2,2]\), while the hyperbolas \(\operatorname{Re}(z)^2-\operatorname{Im}(z)^2=4\) separate regions where \(\lambda\) initially increases or decreases with disorder {\color{black}outside the unperturbed band}. For $W_I>W_R$, $\lambda$ initially increases between the two hyperbolas, whereas for $W_R>W_I$, it initially increases on the outer sides of them. (b)/(c) Localization length \(\lambda\) versus disorder strength \(W\) for (b) real disorder, \(W_R=W\), \(W_I=0\), and (c) imaginary disorder, \(W_I=W\), \(W_R=0\). Blue curves correspond to \(E=-1\) and show a monotonic decrease, while the curves for \(E=2.01\) in (b) and \(z=0.005i\) in (c) exhibit nonmonotonic behavior with a finite-disorder maximum \(W^\ast\). Green dotted curves show the weak-disorder prediction. {\color{black}The in-band curves use the left ordinate, and the outside-band curves and their weak-disorder predictions use the right ordinate.}}
\label{fig:weak_response}
\end{figure}

Let us begin by considering a 1D infinite tight-binding lattice with unit nearest-neighbor hopping, described by the Hamiltonian
\begin{equation}
    \label{lattice}
    H=\sum_{n}\epsilon_n |n\rangle\langle n|
    +\sum_n \left(|n+1\rangle\langle n|+|n\rangle\langle n+1|\right),
\end{equation}
where \(\epsilon_n\) is a complex random on-site potential. Unless stated otherwise, we take \(\epsilon_n=a_n+ib_n\), with \(a_n\) and \(b_n\) independently drawn from box distributions over \([-W_R/2,W_R/2]\) and \([-W_I/2,W_I/2]\), respectively. Here, \(W_R\) and \(W_I\) denote the strengths of the real and imaginary disorder components, respectively, and the Hermitian scenario is recovered for \(W_I=0\). In the unperturbed-lattice limit, i.e. $W_R=W_I=0$, the spectrum is the real interval \(z=E\in[-2,2]\).

\begin{figure*}[t]
    \centering
    \includegraphics[width=0.9\textwidth]{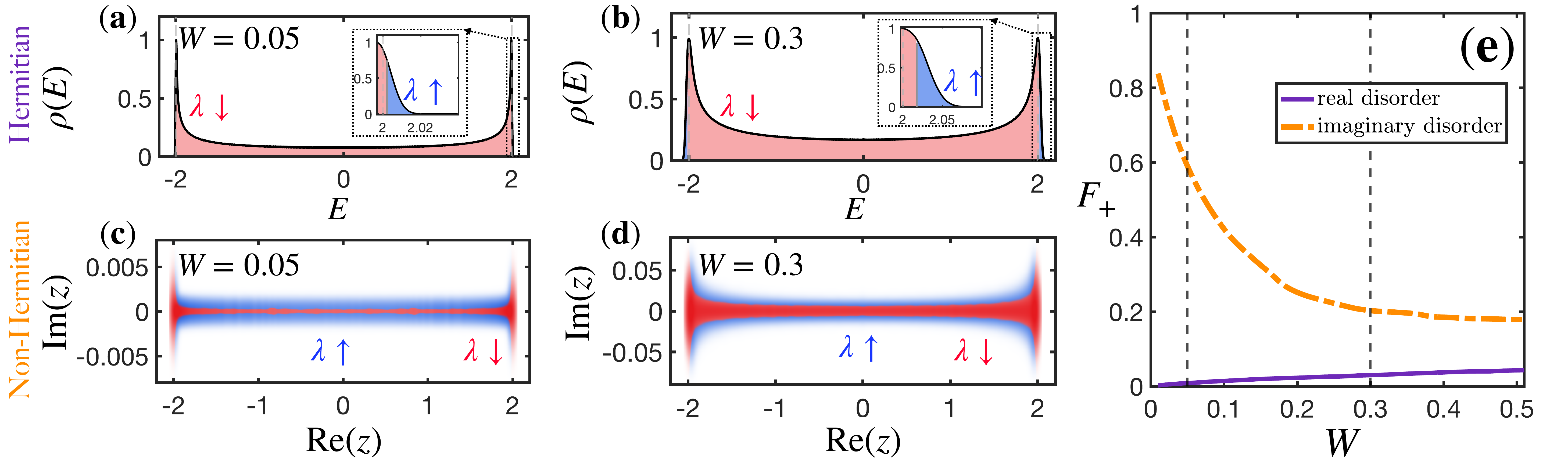}
    \caption{\textbf{Spectral weight of the disorder-enhanced localization-length sector.}
(a)/(b) Density of states $\rho(E)$ for real disorder, $W_R=W$, $W_I=0$, at (a) $W=0.05$ and (b) $W=0.3$. Blue and red shaded regions indicate spectral sectors where the localization length $\lambda$ increases and decreases, respectively, upon a further increase of disorder. Insets show the positive-energy spectral tails beyond $E=2$. (c)/(d) Non-Hermitian density of states $\rho(z)$ for imaginary disorder, $W_I=W$, $W_R=0$, at the same disorder strengths and with the same color convention. (e) Fraction $F_+$ of the spectrum lying in the disorder-enhanced localization-length sector as a function of $W$, for real disorder (purple solid line) and imaginary disorder (orange dash-dotted line). Vertical dashed lines mark the disorder strengths shown in (a)--(d).}
    \label{fig:dos_weight}
\end{figure*}

\begin{figure}
    \centering
    \includegraphics[width=1\columnwidth]{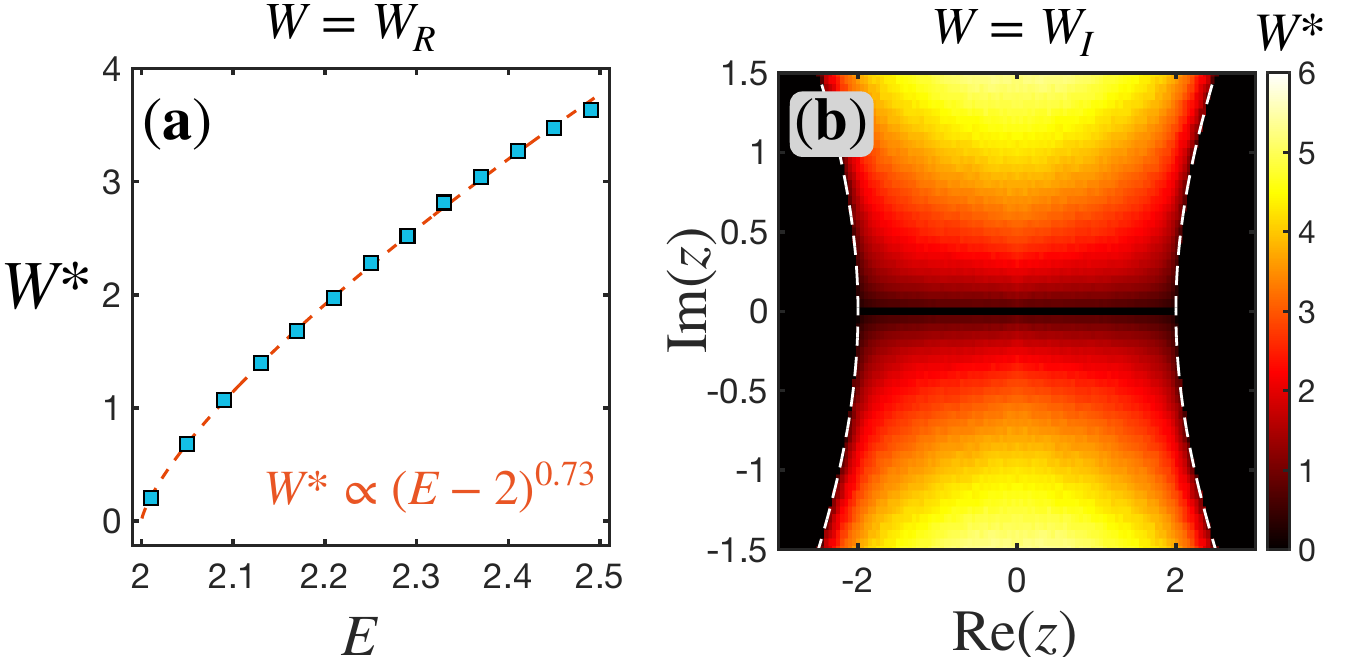}
\caption{\textbf{Peak disorder strength \(W^\ast\) of the localization length}.
(a) Peak disorder strength \(W^\ast\), defined by the maximum of \(\lambda(z,W)\), for real disorder, \(W_R=W\), \(W_I=0\), along the outside-band direction \(z=E>2\). The dashed curve shows the power-law fit \(W^\ast\propto(E-2)^{0.73}\). (b) Map of \(W^\ast(z)\) in the complex-energy plane for imaginary disorder, \(W_I=W\), \(W_R=0\). White dashed curves mark the weak-disorder sign-change boundaries $x^2-y^2=4$; black regions correspond to $W^*=0$.}
\label{fig:peak_strength}
\end{figure}

The central quantity of interest in our work is the \textit{localization length} \(\lambda\) associated with a given complex energy \(z=x+iy\). For a right eigenstate \(|\psi\rangle\) of $H$, with site amplitudes \(\psi_n=\langle n|\psi\rangle\), \(\lambda\) characterizes the typical exponential envelope \(|\psi_n|\sim \exp(-|n-n_0|/\lambda)\) around a localization center \(n_0\); larger \(\lambda\) therefore corresponds to weaker localization in the infinite lattice. The right eigenvalue equation \(H|\psi\rangle=z|\psi\rangle\) gives the recursion \(\psi_{n+1}=(z-\epsilon_n)\psi_n-\psi_{n-1}\). Introducing the ratio \(R_n=\psi_n/\psi_{n-1}\), this can be expressed as
\begin{equation}
\label{riccati}
R_{n+1}=z-\epsilon_n-\frac{1}{R_n}.
\end{equation}
The Lyapunov exponent \(\gamma(z)\) and localization length \(\lambda(z)\) are then obtained from
\begin{equation}
\label{lyapunov}
\gamma(z)=\lim_{L\to\infty}\frac{1}{L}
\sum_{n=1}^{L}\ln |R_n|,
\qquad
\lambda(z)=\gamma(z)^{-1},
\end{equation}
after discarding the transient part of the recursion.

For energies inside the unperturbed band, \(z=E\in[-2,2]\), the unperturbed solutions are extended Bloch waves and the Lyapunov exponent vanishes, \(\gamma_0=0\). Weak disorder then generates a finite Lyapunov exponent, so the originally infinite localization length becomes finite and decreases as disorder grows. Here we focus instead on complex energies outside the unperturbed band, for which the weak-disorder response can be determined perturbatively. For \(z\notin[-2,2]\), the unperturbed lattice equation supports an evanescent solution \(\psi_n\sim \zeta^n\), with \(\zeta(z)=[z-\sqrt{z^2-4}]/2\) and \(|\zeta|<1\), giving the unperturbed Lyapunov exponent \(\gamma_0(z)=-\ln|\zeta(z)|\). Although \(z\) is not an eigenvalue of the unperturbed infinite lattice, \(\gamma_0(z)\) is well defined as the inverse decay length of the corresponding evanescent solution of the recursion \(\psi_{n+1}=z\psi_n-\psi_{n-1}\). It therefore provides the natural reference point for the weak-disorder expansion of \(\gamma(z)\).

{\color{black}To determine the weak-disorder response for generic complex energies and non-Hermitian onsite disorder, we employ a perturbative approach similar to that used by Derrida and Gardner~\cite{DerridaGardner1984} for real-valued random potentials. In the present work, the Hermitian case serves as a benchmark for assessing the broader spectral significance of disorder-enhanced localization lengths in the non-Hermitian regime.}

Writing \(R_n=r(1+\alpha_n)\), where \(r=\zeta^{-1}\) is the stable fixed point of the unperturbed ratio recursion, \(r=z-1/r\), and \(|\alpha_n|\ll 1\), we expand Eq.~\eqref{riccati} perturbatively in the disorder. Since the disorder has zero mean, the first-order contribution to the averaged Lyapunov exponent vanishes. For the uncorrelated potentials considered here, all intersite covariances vanish, so the leading correction depends only on the local non-conjugated second moment \(\langle \epsilon_n^2\rangle\). We thus obtain
\begin{subequations}
\label{eq:weak_gamma}
\begin{gather}
\gamma(z)=\gamma_0(z)+\Delta\gamma^{(2)}(z)+\cdots ,
\label{eq:weak_gamma_expansion}
\\
\Delta\gamma^{(2)}(z)
=
-\mathrm{Re}\!\left[
\frac{\langle\epsilon_n^2\rangle}{2(z^2-4)}
\right].
\label{eq:weak_gamma_general}
\end{gather}
\end{subequations}

For a box complex disorder distribution, \(\langle\epsilon_n^2\rangle=(W_R^2-W_I^2)/12\), and therefore \(\Delta\gamma^{(2)}(z)=-\mathrm{Re}[(W_R^2-W_I^2)/(24(z^2-4))]\). The derivation of Eq.~\eqref{eq:weak_gamma}, including its extension to spatially correlated disorder, is given in Appendix~A, while the expansion through $\mathcal{O}(W^6)$ is developed in the Supplemental Material~\cite{SM}. Since \(\lambda=1/\gamma\), energies where \(\Delta\gamma^{(2)}(z)<0\) correspond to an initial enhancement of the localization length, whereas energies where \(\Delta\gamma^{(2)}(z)>0\) correspond to its conventional decrease. This weak-disorder sign structure is summarized schematically in Fig.~\ref{fig:weak_response}(a): the zero contours separating the two initial responses are given by $x^2-y^2=4$, with $\lambda$ initially increasing between the two hyperbolas for imaginary-dominated disorder, $W_I>W_R$, and on the outer sides of them for real-dominated disorder, $W_R>W_I$. When the real and imaginary disorder strengths are close, the $\mathcal{O}(W^2)$ contribution becomes small, so higher-order terms become important at finite disorder and extend the nonmonotonic-response region beyond the corresponding second-order hyperbolic boundaries, as discussed in~\cite{SM}. {\color{black}In the balanced case, $W_R=W_I$, this contribution vanishes exactly for statistically identical and independent real and imaginary disorder components; we examine how higher onsite moments determine the resulting response in Sec.~\ref{sec:balanced}.}

In Figs.~\ref{fig:weak_response}(b)/(c), we illustrate the weak-disorder sign criterion for the two limiting cases of real disorder \cite{DerridaGardner1984}, \(W_R=W\), \(W_I=0\), and imaginary disorder, \(W_I=W\), \(W_R=0\). In both cases, an energy inside the unperturbed band, here \(E=-1\), displays the conventional monotonic decrease of \(\lambda\) with disorder. By contrast, for energies lying very close to, but outside, the unperturbed band, the response of the localization length changes. We choose \(E=2.01\) in the real-disorder case and \(z=0.005i\) in the imaginary-disorder case, so that these energies lie within the disorder-broadened spectral support of the corresponding models already at small disorder. In both cases, \(\lambda\) initially increases with \(W\), in agreement with the perturbative correction. This increase terminates at a finite disorder strength, which we denote by \(W^\ast\), where \(\lambda(z,W)\) reaches its maximum. The absolute increase of \(\lambda\) due to disorder is especially pronounced in the imaginary-disorder case [Fig.~\ref{fig:weak_response}(c)], where the relevant complex energy lies very close to the unperturbed band's center, yet outside of it. We note that, for nearly balanced real and imaginary disorder, a shallow initial decrease of $\lambda$ may occur for some values of $z$ before it increases toward $W^\ast$; this behavior is not captured at $\mathcal{O}(W^2)$, but emerges upon retaining terms through $\mathcal{O}(W^6)$~\cite{SM}.

{\color{black}Let us here emphasize that the aforementioned weak-disorder response is not specific to box-distributed potentials. For zero-mean, spatially uncorrelated disorder, the leading quadratic correction at any fixed energy $z\notin[-2,2]$ depends only on the non-conjugated second moment $\langle\epsilon_n^2\rangle$, rather than the detailed form of the onsite distribution. Consequently, for a given energy, disorder distributions with the same second moment exhibit the same quadratic response, provided this contribution is nonzero. The robustness of the localization-length enhancement to different disorder distributions is further demonstrated for Gaussian and Laplace disorder in Figs.~S1(a)--S1(d) of the Supplemental Material~\cite{SM}, where both real and imaginary random potentials exhibit the same qualitative behavior as their box-distributed counterparts in Fig.~\ref{fig:weak_response}(b)/(c).}

\section{Spectral weight and finite-disorder maxima}
\label{sec:spectral_weight}
 To determine which parts of the disordered spectrum exhibit the anomalous localization-length response, we next calculate the \textit{density of states} of the underlying random lattices. In the non-Hermitian case, $W_I\neq0$, the density of states is defined in the complex-energy plane as the disorder-averaged number of eigenvalues {\color{black}$dN_{\rm eig}$} per unit area $dA$ around $z=x+iy$, {\color{black}normalized by the number of lattice sites \(N\)},
\begin{equation}
    {\color{black}\rho(z;W)=\frac{1}{N}\left\langle \frac{dN_{\rm eig}}{dA}\right\rangle},
    \qquad dA=dx\,dy,
\end{equation}
with normalization $\int \rho{\color{black}(z;W)}dA=1$. Numerically, \(\rho{\color{black}(z;W)}\) is calculated by diagonalizing large finite lattices with periodic boundary conditions and averaging over numerous disorder realizations. In the Hermitian case, \(W_I=0\), the spectrum remains real and the density of states is instead defined per unit energy, {\color{black}\(\rho(E;W)=N^{-1}\langle dN_{\rm eig}/dE\rangle\)}, with \(\int \rho{\color{black}(E;W)}dE=1\). We emphasize that Eq.~\eqref{lyapunov} gives the growth rate \(\gamma(z)\) of the recursion [Eq. \eqref{riccati}] at any prescribed \(z\); it corresponds to the inverse localization length of an eigenmode only when \(z\) lies within the disorder-broadened spectral support, i.e., $\rho{\color{black}(z;W)}>0$.

We quantify the spectral weight associated with the disorder-enhanced localization-length sector through $F_+(W)=\int_{\Omega_+(W)}\rho{\color{black}(z;W)}\,d\mu$, where $d\mu=dE$ for Hermitian spectra and $d\mu=dA$ for non-Hermitian spectra. Here, $\Omega_+(W)=\{z:\partial_W\lambda(z,W)>0\}$ is defined by varying $W$ at fixed $z$ and fixed ratios $W_R/W$ and $W_I/W$. Thus, $F_+(W)$ gives the fraction of spectral weight at disorder strength $W$ lying in the region where $\lambda$ increases locally with disorder at fixed energy.

As shown in Fig.~2, the spectral weight of the disorder-enhanced localization-length sector is markedly different for real and imaginary disorder. For real disorder~\cite{DerridaGardner1984}, Figs.~2(a)/(b) show the density of states \(\rho(E)\) at \(W=0.05\) and \(W=0.3\), respectively, with blue/red shading indicating energies for which \(\lambda\) increases/decreases upon further increase of \(W\). In both cases, the vast majority of states remains within the unperturbed spectral support, where the localization length decreases with disorder. Consequently, the fraction \(F_+\) of the spectrum associated with increasing \(\lambda\) remains small, with \(F_+<0.1\) over the range shown in Fig.~2(e).

This small spectral fraction does not contradict the fact that stronger disorder pushes more eigenvalues outside the unperturbed band. As \(W\) increases, many of these spectral-tail energies satisfy \(W>W^\ast(z)\), meaning that the maximum of \(\lambda(z,W)\) has already occurred and the localization length is on its decreasing branch. This behavior is consistent with Fig.~3(a), which shows that, for real disorder, the peak disorder strength \(W^\ast\) increases systematically away from the band edge, approximately following \(W^\ast\propto(E-2)^{0.73}\) over the investigated energy range.

By contrast, for imaginary disorder, the spectrum spreads away from the unperturbed band and becomes a genuinely two-dimensional distribution in the complex-energy plane that does not include a purely real line-distribution component. Therefore, already at weak disorder [Fig.~2(c)], a substantial fraction of the spectrum lies in the localization-length enhancement sector, elevating the anomalous disorder dependence of \(\lambda\) to a typical feature of the non-Hermitian spectrum. However, finite $W^\ast$ values also exist across broad regions of the complex-energy plane, as shown in Fig.~3(b), and tend to increase for complex energies farther from the unperturbed band. As a result, increasing \(W\) substantially reduces the anomalous-response spectral sector, with \(F_+\) decreasing from  \(F_+\approx0.6\) at \(W=0.05\) to approximately \(F_+\approx0.2\) at \(W=0.3\), and varying only weakly thereafter [Fig.~2(e)]. At this disorder strength, enhancement is mostly confined to the off-real-axis spectral tails, as illustrated in Fig.~2(d).

The two limiting cases shown in Fig.~2 are representative of the behavior of general complex disorder. For imaginary-dominated disorder, $W_I>W_R$, a substantial anomalous spectral fraction persists, but $F_+$ is systematically reduced as the real component increases. The purely imaginary limit therefore exhibits the largest overlap between the spectrum and the localization-length-enhancement sector. Conversely, for real-dominated disorder, $W_R>W_I$, $F_+$ remains small throughout the investigated range: the imaginary component displaces the Hermitian spectral-tail states into the complex plane, while most of the resulting spectral weight lies in regions where $\lambda$ decreases with disorder. The complementary weak-disorder sectors and finite-disorder maxima underlying these trends for mixed complex disorder are shown in the Supplemental Material~\cite{SM}.

\section{Higher-order moments and localization for balanced complex disorder}
\label{sec:balanced}

The preceding sections establish under which conditions the localization length can initially increase with disorder and what fraction of the spectrum exhibits this behavior. We now turn our attention to how the weak-disorder response can be \textit{controlled} through higher-order statistical moments of the onsite potential.

The second-order criterion derived in Eq. \eqref{eq:weak_gamma_general}  shows that, for uncorrelated complex disorder, the initial localization-length response is governed by the non-conjugated second moment \(\langle\epsilon_n^2\rangle\). {\color{black}We now consider the balanced case, $W_R=W_I=W$, with statistically identical real and imaginary disorder components. From the expression $\epsilon_n=a_n+ib_n$, we write $a_n=WX_n$ and $b_n=WY_n$, where $X_n$ and $Y_n$ are statistically independent and drawn from the same symmetric distribution. For box disorder, they are uniformly distributed over $[-1/2,1/2]$, with probability density $p_{\mathrm{B}}(u)=1$ for $|u|\leq1/2$ and zero otherwise. For Laplace disorder, the corresponding density is $p_{\mathrm{L}}(u)=e^{-|u|}/2$, $u\in\mathbb{R}$. Thus, $W$ denotes the width of each box-distributed component in the first case and the exponential scale parameter in the second.}

{\color{black}In both cases, the real and imaginary components have equal second moments, implying $\langle\epsilon_n^2\rangle=W^2\langle(X_n+iY_n)^2\rangle=0$.} Consequently, the second-order correction vanishes {\color{black}for every fixed \(z\notin[-2,2]\)}. The leading response is therefore determined by higher non-conjugated moments and can depend qualitatively on the onsite distribution.

\begin{figure}[t]
\centering
\includegraphics[width=\columnwidth]{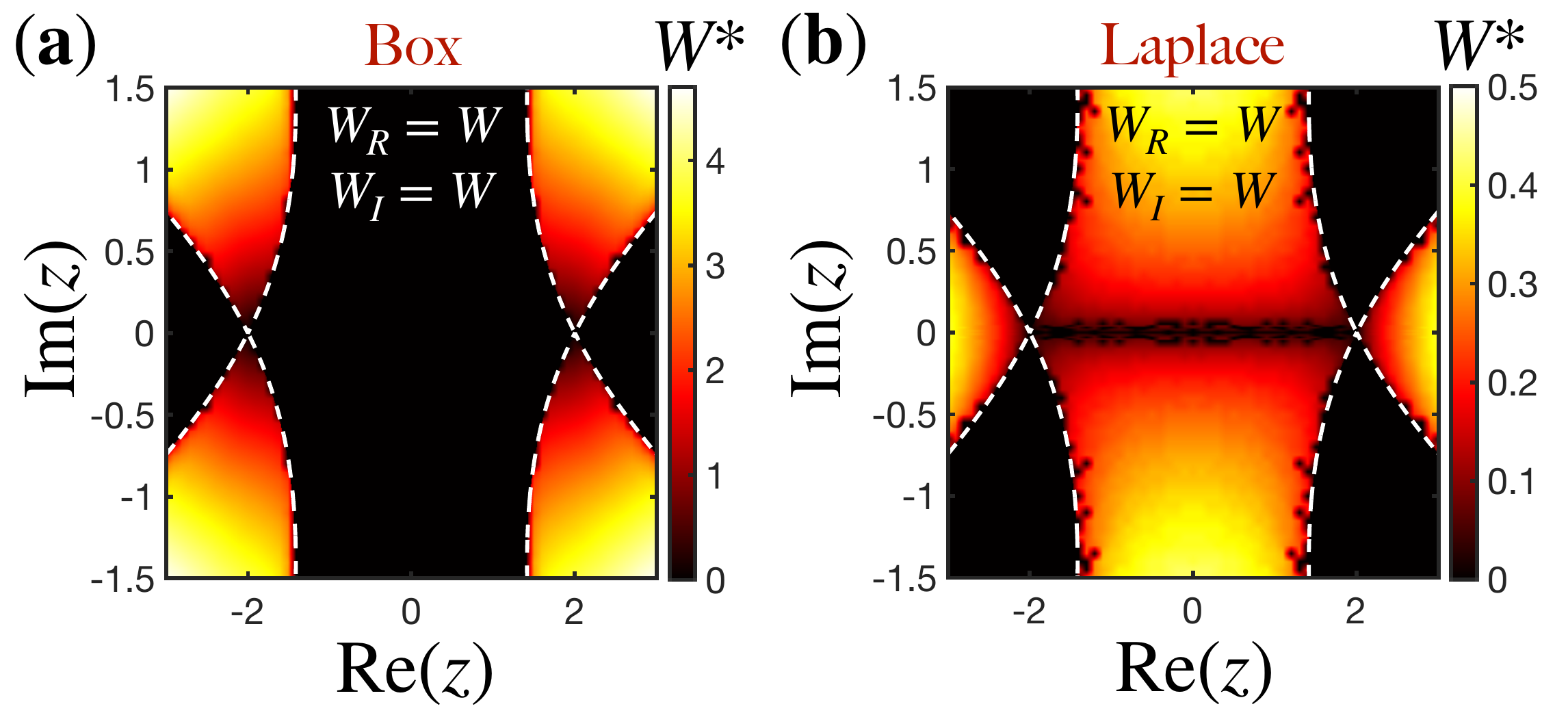}
\caption{\textbf{Peak disorder strength for balanced complex disorder.}
Maps of \(W^\ast(z)\) for statistically identical and independent real and imaginary components drawn from (a) box and (b) Laplace distributions. In both cases the second-order response vanishes and the leading correction is fourth order away from the dashed curves. The opposite signs of the fourth moments {\color{black}yield complementary leading weak-disorder responses, reflected in {\color{black} complementary} finite-\(W^\ast\) sectors.} White dashed curves mark the fourth-order sign-change boundaries of Eq.~\eqref{eq:fourth_order_boundary}.}
\label{fig:balanced_distributions}
\end{figure}

For the box and Laplace distributions defined above, the first nonzero contribution arises at fourth order. Defining $\mu_4\equiv\langle(X_n+iY_n)^4\rangle$, we obtain
\begin{equation}
\mu_4=
\begin{cases}
-1/60, & \text{box disorder},\\
24, & \text{Laplace disorder}.
\end{cases}
\label{eq:balanced_fourth_moment}
\end{equation}
{\color{black}For Gaussian disorder with statistically identical and independent real and imaginary components, by contrast,} \(X_n+iY_n\) is circularly symmetric. This symmetry forces all non-conjugated moments to vanish, so no perturbative correction arises within the weak-disorder expansion considered here.

The fourth-order expansion is derived in the Supplemental Material~\cite{SM}. For box and Laplace disorder, the leading correction to the Lyapunov exponent is
\begin{equation}
\Delta\gamma^{(4)}(z)
=
-\frac{\mu_4W^4}{4}
\operatorname{Re}
\left[
\frac{1}{(z^2-4)^2}
\right].
\label{eq:fourth_order_balanced}
\end{equation}
Because \(\lambda=1/\gamma\), negative values of
\(\Delta\gamma^{(4)}\) correspond to an initial increase of the localization length. Writing \(z=x+iy\), the fourth-order sign-change boundaries are
\begin{equation}
(x^2-y^2-4)^2-4x^2y^2=0.
\label{eq:fourth_order_boundary}
\end{equation}

Because \(\mu_4\) has opposite signs for box and Laplace disorder, Eq.~\eqref{eq:fourth_order_balanced} predicts complementary localization-length responses on opposite sides of the same fourth-order boundaries. In Fig.~\ref{fig:balanced_distributions}, we confirm the validity of this sign criterion and demonstrate that the predicted enhancement persists up to a finite disorder strength: the finite-\(W^\ast\) sectors selected by the two distributions are {\color{black} complementary}. Thus, balanced complex disorder ensembles with identical real and imaginary strengths can generate opposite localization-length responses to increasing disorder solely because their onsite distributions have different higher moments.

\section{Controlling localization through spatial correlations}
\label{sec:correlations}

Having established the role of higher-order onsite moments in determining the initial localization-length response, we now examine how spatial correlations can provide an additional means of controlling and even reversing this response without altering the local disorder distribution. More generally, spatial correlations~\cite{Dunlap1990,Heinrichs1995,Izrailev1995,Naether2013,Major2016,Hu2025Residue,Jin2025Delocalization} enter in $\Delta\gamma^{(2)}$ through the non-conjugated covariances $C_m=\langle\epsilon_n\epsilon_{n+m}\rangle$. In this case, the local second moment in Eq.~\eqref{eq:weak_gamma_general} is replaced by the effective covariance
\begin{equation}
C_{\rm eff}(z)=C_0+2\sum_{m=1}^{\infty}C_m\zeta(z)^{2m},
\label{eq:effective_covariance}
\end{equation}
and the general second-order Lyapunov correction becomes
\begin{equation}
\Delta\gamma^{(2)}(z)=-\operatorname{Re}\left[\frac{C_{\rm eff}(z)}{2(z^2-4)}\right].
\label{eq:correlated_gamma}
\end{equation}
Thus, the sign of the weak-disorder correction is no longer fixed solely by the local second moment, but by the real part of $C_{\rm eff}(z)/(z^2-4)$. Since the correlation terms are weighted by the energy-dependent factor $\zeta(z)^{2m}$, they can add constructively or destructively to the local contribution. By increasing the strength of correlations, these additional terms can therefore compensate, suppress, or even overcome the uncorrelated contribution, leading to a reversal of the initial localization-length response to disorder.

\begin{figure}
    \centering
    \includegraphics[width=1\columnwidth]{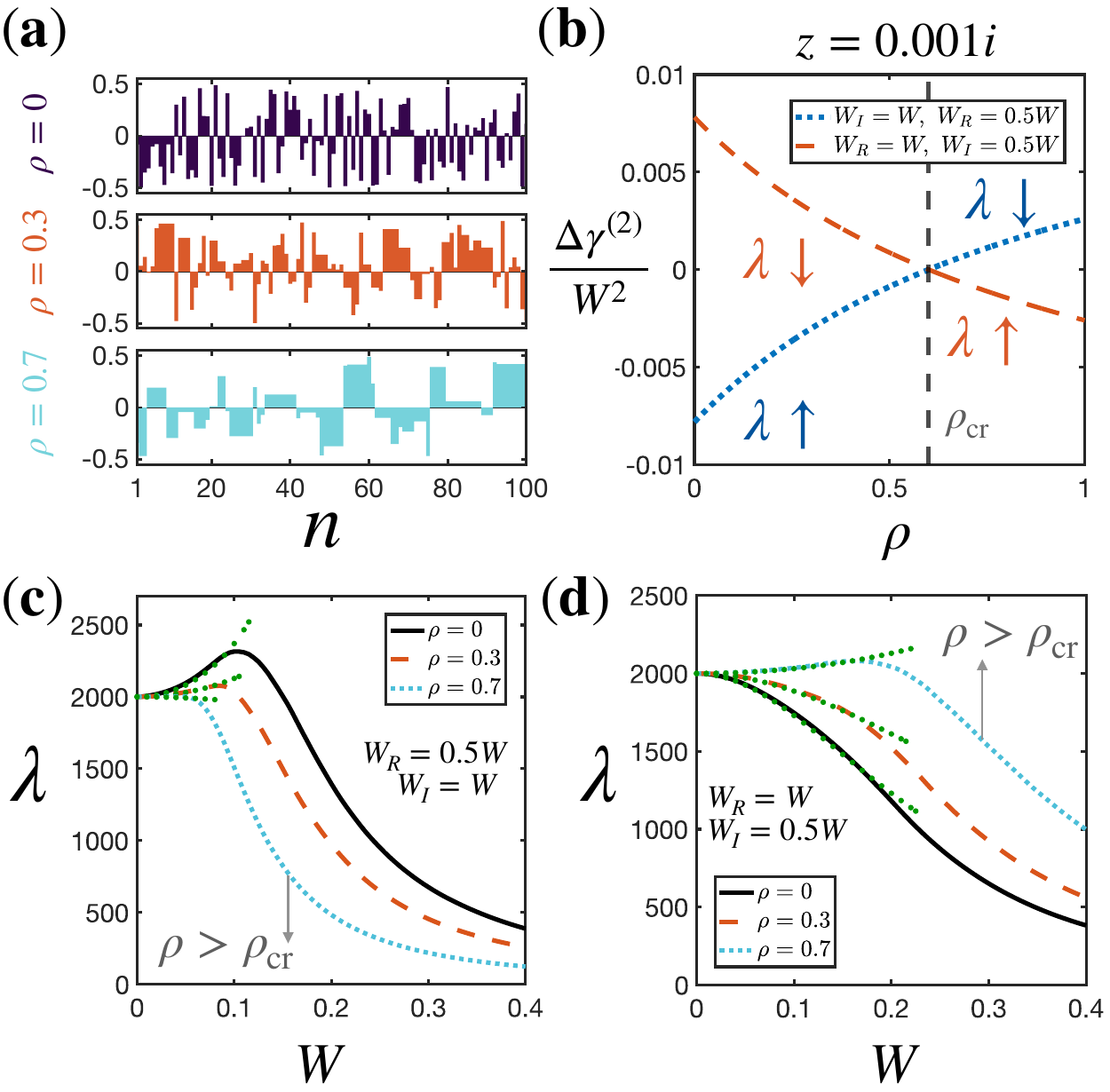}
\caption{\textbf{Control of the localization-length response through disorder correlations}. (a) Representative realizations of correlated disorder with correlation coefficients \(\rho=0\), \(\rho=0.3\), and \(\rho=0.7\). (b) Second-order Lyapunov correction coefficient \(\Delta\gamma^{(2)}/W^2\) at \(z=0.001i\), a spectral point lying in a region of nonzero density of states for the disorder ensembles considered, as a function of the correlation coefficient \(\rho\) for imaginary-dominated disorder, \(W_I=W\), \(W_R=0.5W\), and real-dominated disorder, \(W_R=W\), \(W_I=0.5W\). (c)/(d) Localization length \(\lambda\) versus disorder strength \(W\) for different correlation coefficients \(\rho\), shown {\color{black}at \(z=0.001i\)} for (c) \(W_R=0.5W\), \(W_I=W\), and (d) \(W_R=W\), \(W_I=0.5W\). {\color{black}Green dotted curves show the weak-disorder predictions.}}
\label{fig:correlations}
\end{figure}

To demonstrate this control mechanism, we consider a persistent box-disorder model, \(\epsilon_n=W_RX_n+iW_IY_n\), in which \(X_n\) and \(Y_n\) have the same local box distributions as in the uncorrelated case. Spatial correlations are introduced only in the dominant disorder component. Namely, the value of the dominant disorder component at site \(n+1\) is taken to be equal to that at site \(n\) with probability \(\rho\), whereas with probability \(1-\rho\) it is redrawn independently from the same zero-mean box distribution. Therefore, \(\rho\) sets the persistence probability of the disorder landscape and gives rise to domains of equal onsite values, with mean domain length \(1/(1-\rho)\), while leaving the local disorder strength unchanged. For \(W_I>W_R\), this construction is applied to \(Y_n\), yielding \(\langle Y_nY_{n+m}\rangle=\rho^m/12\), whereas \(X_n\) remains spatially uncorrelated. Conversely, for \(W_R>W_I\), it is applied to \(X_n\), yielding \(\langle X_nX_{n+m}\rangle=\rho^m/12\), whereas \(Y_n\) remains spatially uncorrelated. This persistent model is used as a minimal representative realization of the covariance-control mechanism. The corresponding model-specific effective covariances and the analytic expression for the critical persistence $\rho_{\mathrm{cr}}$ are derived in~\cite{SM}.

We now illustrate this correlation-induced control in Fig.~\ref{fig:correlations}, choosing \(z=0.001i\), which lies in a region of nonzero density of states for the corresponding disorder ensembles over the finite-disorder range considered. The resulting coefficient \(\Delta\gamma^{(2)}/W^2\) changes continuously with \(\rho\) and crosses zero at a critical value \(\rho_{\mathrm{cr}}\approx 0.6\) [Fig.~\ref{fig:correlations}(b)], thereby predicting a reversal of the weak-disorder response. Figures~\ref{fig:correlations}(c)/(d) confirm this prediction numerically using Eq.~\eqref{lyapunov}: in the imaginary-dominated case, correlations beyond \(\rho_{\mathrm{cr}}\approx 0.6\) convert the anomalous enhancement into a conventional decrease of \(\lambda\), whereas in the real-dominated case they turn an initially decreasing \(\lambda\) into a transiently increasing one. Thus, spatial correlations provide an independent control knob that can reverse the disorder response of localization lengths without changing the local disorder strength.

\raggedbottom
\section{Discussion and Conclusions}

{\color{black}In this work, we have shown that increasing disorder can initially enhance localization lengths at fixed eigenenergies outside the unperturbed band of a one-dimensional lattice, with the enhancement persisting up to finite, energy-dependent disorder strengths. While this behavior is largely confined to spectral-tail states in Hermitian systems, it can involve a substantial fraction of the complex spectrum in non-Hermitian lattices with predominantly imaginary disorder. Beyond this spectral distinction, we show that the initial localization-length response can be systematically controlled through the statistical properties of disorder. For uncorrelated complex disorder, the response is governed by the non-conjugated second moment of the onsite potential. When this contribution vanishes, as in balanced complex disorder, higher-order moments can produce opposite responses for different onsite distributions. Spatial correlations provide an additional means of controlling and even reversing the initial response without altering the local disorder distribution.}

{\color{black}We also note that the nonmonotonic dependence of localization lengths on disorder shares a qualitative feature with reentrant insulator--metal--insulator transitions in three-dimensional Anderson systems~\cite{Reentrant1985,Reentrant1987,deQueiroz2001}. Both phenomena exhibit an initial weakening of localization followed by its reinforcement as disorder increases at fixed energy. However, while the reentrant behavior in three dimensions involves mobility edges and transitions between localized and extended states, the one-dimensional systems considered here remain localized throughout, with the nonmonotonic response manifesting itself in the spatial decay lengths of the eigenstates. Related nonmonotonic disorder dependence has also been investigated for other observables in random systems, such as conductance fluctuations in disordered wires~\cite{Mirlin1994,Gopar2002}.}

{\color{black}Importantly, the anomalous localization-length response analyzed in this work is directly accessible to experimental observation in photonic platforms, where disorder can be engineered through spatial variations of the refractive index and the introduction of optical gain or loss. Such possibilities are available in coupled optical waveguide arrays and synthetic photonic mesh lattices, which provide versatile settings for investigating both Hermitian and non-Hermitian disorder~\cite{Schwartz2007,Lahini2008,Regensburger2012,Weidemann2021}. 
In particular, within coupled-mode theory, the evolution of the optical field amplitudes in evanescently coupled waveguide arrays is mathematically equivalent to the Schr\"odinger equation of a discrete tight-binding lattice, with the propagation distance playing the role of time~\cite{Yariv1973,Christodoulides2003,Szameit2010}. This correspondence allows the spatial structure of localized eigenmodes to be directly probed through optical intensity measurements. Indeed, Anderson-localized modes and their spatial profiles have already been experimentally probed in disordered photonic lattices~\cite{Schwartz2007,Lahini2008}, while localization arising from randomly distributed dissipation has been demonstrated in synthetic photonic lattices~\cite{Weidemann2021}. By suitably preparing the input field to preferentially excite a particular localized eigenmode, its spatial intensity distribution can be observed during propagation, with the onsite intensities following $|\psi_n|^2\propto\exp[-2|n-n_0|/\lambda]$ away from the localization center $n_0$. The localization length is therefore a directly measurable quantity, obtainable from the exponential decay of the spatial intensity profile. Comparing eigenmodes within narrow complex-energy windows across disorder ensembles of different strengths would consequently provide a means of experimentally observing the predicted enhancement and its control through disorder statistics.}

{\color{black}More broadly, our results establish disorder statistics as a means of engineering the localization properties of non-Hermitian lattices. By tailoring the higher-order moments and spatial correlations of the random potential, one can control not only the degree of localization, but also whether localization is initially strengthened or weakened as disorder increases. These findings open possibilities for designing non-Hermitian disordered systems with prescribed localization-length responses.}

\section*{Acknowledgments}
The authors acknowledge the financial support provided by the European Research Council (ERC) under the Consolidator Grant Agreement No. 101045135 (Beyond$\_$Anderson). 

\setcounter{secnumdepth}{1}
\appendix

\section{Derivation of the weak-disorder Lyapunov correction}
\label{app:weak_derivation}

We derive the leading weak-disorder correction to the Lyapunov exponent for complex energies \(z\notin[-2,2]\). In the absence of disorder, Eq.~\eqref{riccati} reduces to \(R_{n+1}=z-1/R_n\). Its two fixed points satisfy \(R^2-zR+1=0\). We have
$\zeta=\frac{z-\sqrt{z^2-4}}{2}$,
choosing the branch for which \(|\zeta|<1\), and take \(r=\zeta^{-1}\). The fixed-point relation is \(r=z-1/r\), or equivalently \(z=r+1/r\). The unperturbed Lyapunov exponent is therefore
\(\gamma_0=\ln|r|=-\ln|\zeta|\). For stationary ergodic disorder, the Lyapunov exponent is self-averaging, so the ensemble averages used below yield the same infinite-chain quantity defined in Eq.~\eqref{lyapunov}.

To verify that \(r\) is the stable fixed point of the forward ratio recursion, we write \(R_n=r(1+\alpha_n)\) in the unperturbed problem. Using \(z=r+1/r\), we obtain
\(\alpha_{n+1}=\zeta^2\alpha_n/(1+\alpha_n)\). For \(|\alpha_n|\ll1\), this becomes
\(\alpha_{n+1}\simeq\zeta^2\alpha_n\), and repeated iteration gives
\(\alpha_{n+m}\simeq\zeta^{2m}\alpha_n\). Since \(|\zeta|<1\), it follows that \(\alpha_{n+m}\to0\), and hence \(R_{n+m}\to r\), as \(m\to\infty\).

We now include weak disorder and write again \(R_n=r(1+\alpha_n)\). Substitution into Eq. ~\eqref{riccati}, followed by use of \(z=r+1/r\), gives the exact recursion
\begin{equation}
\alpha_{n+1}
=
-\zeta\epsilon_n
+
\frac{\zeta^2\alpha_n}{1+\alpha_n}.
\label{app:alpha_exact}
\end{equation}
Since \(\epsilon_n=\mathcal{O}(W)\), the disorder-induced quantity \(\alpha_n\) is also of order \(\mathcal{O}(W)\). Using
\((1+\alpha_n)^{-1}=1-\alpha_n+\alpha_n^2+\cdots\), Eq.~\eqref{app:alpha_exact} becomes
\begin{equation}
\alpha_{n+1}
=
-\zeta\epsilon_n
+
\zeta^2\alpha_n
-
\zeta^2\alpha_n^2
+
\mathcal{O}(W^3).
\label{app:alpha_expansion}
\end{equation}
We introduce
\(\alpha_n=\alpha_n^{(1)}+\alpha_n^{(2)}+\mathcal{O}(W^3)\), where
\(\alpha_n^{(j)}=\mathcal{O}(W^j)\). Equating terms of equal order in \(W\) gives
\begin{subequations}
\label{app:alpha_orders}
\begin{align}
\alpha_{n+1}^{(1)}
&=
\zeta^2\alpha_n^{(1)}
-
\zeta\epsilon_n,
\label{app:alpha_first}
\\
\alpha_{n+1}^{(2)}
&=
\zeta^2\alpha_n^{(2)}
-
\zeta^2\bigl(\alpha_n^{(1)}\bigr)^2.
\label{app:alpha_second}
\end{align}
\end{subequations}

Iterating Eq.~\eqref{app:alpha_first} backward produces a homogeneous contribution proportional to \(\zeta^{2M}\), which vanishes as \(M\to\infty\). After discarding this transient, the stationary first-order solution is
\begin{equation}
\alpha_n^{(1)}
=
-\zeta
\sum_{m=0}^{\infty}
\zeta^{2m}\epsilon_{n-1-m}.
\label{app:first_stationary}
\end{equation}
For zero-mean disorder, Eq.~\eqref{app:first_stationary} immediately gives
\(\langle\alpha_n^{(1)}\rangle=0\).

To include spatial correlations, we define the non-conjugated covariance of a stationary disorder ensemble as
\[
C_p=\langle\epsilon_n\epsilon_{n+p}\rangle,
\qquad
C_{-p}=C_p.
\]
Squaring Eq.~\eqref{app:first_stationary}, averaging, and grouping terms according to their separation \(p\) gives the energy-dependent effective covariance
\begin{equation}
C_{\mathrm{eff}}(z)
=
C_0
+
2\sum_{p=1}^{\infty}
C_p\zeta(z)^{2p}.
\label{app:effective_covariance}
\end{equation}
The non-conjugated second moment of the first-order correction is then
\begin{equation}
M_2
\equiv
\left\langle
\bigl(\alpha_n^{(1)}\bigr)^2
\right\rangle
=
\frac{\zeta^2C_{\mathrm{eff}}(z)}
{1-\zeta^4}.
\label{app:first_moment_general}
\end{equation}

After the transient has disappeared, the averaged second-order contribution is independent of \(n\). Defining
\(A_2=\langle\alpha_n^{(2)}\rangle\), the average of Eq.~\eqref{app:alpha_second} gives
\begin{equation}
A_2
=
\zeta^2A_2
-
\zeta^2M_2.
\label{app:second_average}
\end{equation}
Solving for \(A_2\) and using Eq.~\eqref{app:first_moment_general}, we find
\begin{equation}
A_2
=
-\frac{\zeta^4C_{\mathrm{eff}}(z)}
{(1-\zeta^2)(1-\zeta^4)}.
\label{app:second_mean}
\end{equation}

Finally, using \(R_n=r(1+\alpha_n)\), we expand the complex logarithm around \(\alpha_n=0\):
\begin{equation}
\ln|R_n|
=
\ln|r|
+
\operatorname{Re}\!\left(
\alpha_n-\frac{\alpha_n^2}{2}
\right)
+
\mathcal{O}(W^3).
\label{app:log_expansion}
\end{equation}
Substituting
\(\alpha_n=\alpha_n^{(1)}+\alpha_n^{(2)}+\mathcal{O}(W^3)\), averaging, and using
\(\langle\alpha_n^{(1)}\rangle=0\), we obtain
\begin{equation}
\gamma(z)
=
\gamma_0(z)
+
\operatorname{Re}\!\left(
A_2-\frac{M_2}{2}
\right)
+
\mathcal{O}(W^3).
\label{app:gamma_average}
\end{equation}
Equations~\eqref{app:first_moment_general} and \eqref{app:second_mean} yield
\begin{equation}
A_2-\frac{M_2}{2}
=
-\frac{\zeta^2C_{\mathrm{eff}}(z)}
{2(1-\zeta^2)^2}.
\label{app:gamma_zeta}
\end{equation}
Since \(z=\zeta+\zeta^{-1}\), we have
\begin{equation}
z^2-4
=
\left(\zeta-\zeta^{-1}\right)^2
=
\frac{(1-\zeta^2)^2}{\zeta^2}.
\label{app:zeta_identity}
\end{equation}
The general second-order Lyapunov correction is therefore
\begin{equation}
\Delta\gamma^{(2)}(z)
=
-\operatorname{Re}\!\left[
\frac{C_{\mathrm{eff}}(z)}
{2(z^2-4)}
\right].
\label{app:final_correlated}
\end{equation}

For uncorrelated disorder,
\(C_p=0\) for \(p\geq1\), so that
\(C_{\mathrm{eff}}(z)=C_0=\langle\epsilon_n^2\rangle\). Equation~\eqref{app:final_correlated} then reduces to
\begin{equation}
\Delta\gamma^{(2)}(z)
=
-\operatorname{Re}\!\left[
\frac{\langle\epsilon_n^2\rangle}
{2(z^2-4)}
\right],
\label{app:final_uncorrelated}
\end{equation}
which is Eq.~\eqref{eq:weak_gamma_general} of the main text.

For the independent box-distributed components
\(\epsilon_n=a_n+ib_n\) used in the main text, independence and zero mean imply
\(\langle a_nb_n\rangle=0\). Moreover,
\(\langle a_n^2\rangle=W_R^2/12\) and
\(\langle b_n^2\rangle=W_I^2/12\). It follows that
\begin{equation}
\langle\epsilon_n^2\rangle
=
\langle a_n^2\rangle
-
\langle b_n^2\rangle
=
\frac{W_R^2-W_I^2}{12}.
\label{app:box_variance}
\end{equation}
Substitution into Eq.~\eqref{app:final_uncorrelated} gives the box-disorder expression reported in the main text.

\bibliography{references}
\end{document}